\documentclass[unnumsec,webpdf,contemporary,large]{oup-authoring-template}
\usepackage{graphicx}
\usepackage{bm}
\usepackage{xcolor}
\usepackage{amsmath,amssymb,amsfonts}
\usepackage{natbib}

\providecommand{\societylogo}{}

\newcommand{\codeurl}{https://github.com/Jaidhar-689/PL-analysis-of-Carpet-3-300-TeV-Photon-Event.git}
\newcommand{\ELV}{E_{\rm LV}}
\newcommand{\aLV}{a_{\rm LV}}
\begin{document}
\journaltitle{ Europhysics letters}
\DOI{xxxx}
\copyrightyear{2026}
\pubyear{2026}
\vol{XX}
\issue{x}
\access{Published: }

\firstpage{1}

\title[PL analysis of GRB221009A]{Profile Likelihood Analysis of Lorentz Invariance Violation with the Carpet-3 300 TeV Photon for GRB 221009A}

\author[1]{Jaidhar Ramagiri}
\author[2,$\ast$]{Shantanu Desai}

\address[1,2]{\orgdiv{Department of Physics}, \orgname{IIT Hyderabad}, \orgaddress{\street{Kandi}, \postcode{500084}, \state{Telangana}, \country{India}}}

\corresp[$\ast$]{Corresponding author. \href{email:shntn05@gmail.com}{shntn05@gmail.com}}

\received{Date}{0}{Year}
\revised{Date}{0}{Year}
\accepted{Date}{0}{Year}

\abstract{
A recent Bayesian inference-based  analysis   showed that  a candidate 300~TeV photon detected by the Carpet-3 detector from  GRB~221009A, together with other lower-energy photons,  is consistent with subluminal linear Lorentz invariance violation (LIV), having energy scale $\ELV\sim3\times10^{17}$~GeV. We repeat this analysis with a frequentist profile likelihood (PL) for the same four photon datasets: 14 multi-GeV \textit{Fermi} photons, 17 photons spanning GeV-TeV energies, and each of these with the Carpet-3 photon added. The three astrophysical nuisance parameters (the coefficient $\alpha$ of the energy-dependent intrinsic lag, and the mean $\mu$ and scatter $v$ of a common intrinsic delay) are profiled out, and $\ELV$ is the only parameter of interest. We find best-fit values $\ELV=(3.1$--$3.4)\times10^{17}$~GeV, with $1\sigma$ intervals of about $-0.7/+1.0\times10^{17}$~GeV, all within $0.3\sigma$ of the Bayesian posterior medians. We find that the confidence intervals are  the same for Nelder--Mead, BFGS and Levenberg--Marquardt minimization algorithms. } 

\keywords[Abbreviations]{Gamma-ray Bursts, Lorentz Invariance Violation, Frequentist Analysis}
\maketitle

\section{Introduction}
\label{sec:intro}

Many approaches to quantum gravity predict that Lorentz invariance is broken or deformed at energies approaching the Planck scale, $E_{\rm Pl}\simeq1.22\times10^{19}$~GeV~\citep{Mattingly}. A generic low-energy signature is an energy-dependent photon speed, which over cosmological distances produces arrival-time differences between photons of different energies emitted simultaneously~\citep{AmelinoCamelia1998,JacobPiran2008}. Gamma-ray bursts (GRBs) are well suited to this test because they are bright, transient, and located at cosmological redshifts. A large literature has used GRB time delays and spectral lags to constrain the LIV energy scale; for reviews, see ~\cite{Desai2024,WeiWu2022}.

The observed delay is the sum of the LIV-induced delay and an unknown intrinsic, astrophysical delay at the source. There is still no  well-understood physical model for the intrinsic mechanism, and consequently  different parametric  models have been used for the intrinsic delay~\citep{Desai2024}.
Most analyses treat the intrinsic delay terms as  nuisance parameters and marginalize over them with Bayesian Markov chain Monte Carlo (MCMC) sampling. Frequentist analyses using  graphical profile likelihood (usually referred to as profile likelihood), in which the nuisance parameters are profiled for each fixed value of the parameter of interest, have recently been applied to GRB spectral lags~\citep{DesaiGanguly2025,RamakrishnanDesai2025,RamakrishnanDesai2025b}, following their resurgence in cosmological analyses~\citep{HeroldKomatsu2022,CampetiKomatsu2022,Heroldetal2025,Karwal26,Barua} (and references therein). The profile likelihood does not require prior distributions, unlike Bayesian inference. Furthermore,  under  a monotonic reparametrization such as $\aLV=1/\ELV$,  the confidence intervals can be  trivially transformed~\citep{Heroldetal2025}.

GRB~221009A, the ``brightest-of-all-time'' burst at $z\simeq0.151$, was detected from MeV energies by Fermi-LAT~\cite{FERMILATBOAT}  up to $\sim$13--18~TeV energies by LHAASO~\citep{Huang2022GCN,Cao2023LHAASO,BOAT}.     Most recently, the Carpet-3 experiment reported a photon-like air shower event  with a reconstructed energy of $300^{+43}_{-38}$~TeV, potentially associated with this GRB~\citep{Dzhappuev2025}. The photon was spatially coincident with the burst and arrived $4536$~s after the \textit{Fermi}-GBM trigger. 
 The quoted chance-coincidence probability for this event with a background photon-like event is $\sim0.9\%$~\citep{Dzhappuev2025} corresponding to a significance of $2.4\sigma$. At this redshift and energy, standard extragalactic background light (EBL) attenuation is expected to be severe, which has motivated LIV interpretations~\citep{LiMa2023}.

In a recent work,~\cite{SongMa2025Carpet3} combined the Carpet-3 photon with earlier datasets~\citep{SongMa2024PLB,SongMa2025ApJ} using an energy-dependent intrinsic time-delay model and found it consistent with a subluminal linear LIV with $\ELV\sim3\times10^{17}$~GeV, using a Bayesian regression analysis, where $\ELV$ corresponds to the energy scale for Lorentz invariance violation. We repeat their analysis using the profile-likelihood approach adopted in our recent works, with the same four datasets and likelihood, to examine whether their conclusions are robust with respect to the choice of statistical framework.
 This is the first profile likelihood based analysis of GRB spectral lag data at TeV energies.

This manuscript is organized as follows. Section~\ref{sec:method} describes the data, model and profile likelihood procedure. Section~\ref{sec:results} presents the results, which are discussed in Sec.~\ref{sec:discussion}. We conclude in Sec.~\ref{sec:conclusions}.

\section{Data and Methodology}
\label{sec:method}

\subsection{Datasets}
\label{sec:data}
We use the same four datasets as those in  ~\cite{SongMa2025Carpet3}, which we describe below:
\begin{enumerate}
    \item \textbf{14 photons}: 14 multi-GeV photons detected by the \textit{Fermi} gamma-ray  telescope from several GRBs, previously studied in ~\cite{XuMa2016a,XuMa2016b,SongMa2024PLB} (maximum source-frame energy $\approx147$~GeV);
    \item \textbf{14 photons + Carpet-3}: the above plus the Carpet-3 photon (15 photons);
    \item \textbf{17 photons}: the 14 photons plus the 99.3~GeV \textit{Fermi} photon of GRB~221009A~\citep{Lesage2023,ZhuMa2023}, the 1.07~TeV MAGIC photon of GRB~190114C~\citep{Acciari2019,Acciari2020}, and the 12.2~TeV LHAASO photon of GRB~221009A~\citep{Cao2023LHAASO} (with a maximum source-frame energy $1.4\times10^4$~GeV);
    \item \textbf{17 photons + Carpet-3}: all 18 photons (maximum source-frame energy $3.45\times10^5$~GeV).
\end{enumerate}
The photon energies, $K_1$ factors (cf. Eq.~\ref{eq:K1}), delays and their uncertainties for the 14 and 3 photons are taken from ~\cite{SongMa2024PLB,SongMa2025ApJ,SongMa2025Carpet3} and are collated  in Appendix~\ref{sec:appendix_data}; note that these datasets contain photons from several bursts, in addition to  GRB~221009A.

For the Carpet-3 photon we use $z=0.151$, an observed energy $E_{\rm o}=300$~TeV with a symmetric $13.5\%$ uncertainty (the quoted $^{+43}_{-38}$~TeV is symmetrized), and an arrival time of $4536$~s after the \textit{Fermi}-GBM trigger.
The delay is measured relative to the low-energy reference time of $251.33$~s (with an uncertainty of $5$~s), corresponding to the first significant peak in the low-energy light curve of GRB~221009A observed by the \textit{Fermi} Gamma-ray Burst Monitor (GBM) in the energy range from 20 keV to 40 MeV ~\citep{SongMaBo_3,Lesage2023}. Thus, $\Delta t_{\rm obs}=(4536-251.33)$~s. The delay is divided by $(1+z)$, the source-frame energy is $E_s=(1+z)E_{\rm o}$, and the $13\%$ energy uncertainty is propagated to both $E_s$ and $K_1$.
For our analysis, we adopt a flat $\Lambda$CDM cosmology with $H_0=67.36$~km\,s$^{-1}$\,Mpc$^{-1}$, $\Omega_m=0.3153$ and $\Omega_\Lambda=0.6847$~\citep{Planck2018}.

\subsection{Time-delay model}
Following ~\cite{JacobPiran2008,SongMa2025Carpet3}, the modified photon dispersion relation is $E^2\simeq p^2c^2\,[1-s_n(pc/E_{{\rm LV},n})^n]$, with $s_n=+1$ ($-1$) for subluminal (superluminal) propagation. We consider the subluminal linear case ($n=1$, $s_n=+1$) as in ~\cite{SongMa2025Carpet3}. The observed delay between a high- and a low-energy photon is
\begin{equation}
\Delta t_{\rm obs} = \Delta t_{\rm LV} + (1+z)\,\Delta t_{\rm in},
\end{equation}
where $\Delta t_{\rm in}$ is the intrinsic emission delay. Dividing by $(1+z)$,
\begin{equation}
y\equiv\frac{\Delta t_{\rm obs}}{1+z} = \Delta t_{\rm in} + \aLV\,K_1 ,
\label{eq:delay}
\end{equation}
with $\aLV\equiv1/\ELV$ and
\begin{equation}
K_1 = \frac{1}{H_0}\,\frac{E_{\rm o}}{1+z}\int_0^{z}\frac{(1+z')\,dz'}{\sqrt{\Omega_m(1+z')^3+\Omega_\Lambda}},
\label{eq:K1}
\end{equation}
where $\ELV$ corresponds to the scale of LIV.  Here,  we have neglected the energy of the low-energy reference photon, $E_{\rm low}\ll E_{\rm o}$, since it is in the range from 20 keV to 40 MeV~\cite{Lesage2023}, and much smaller compared  to the GeV photons considered for this analysis. For the intrinsic term we use the energy-dependent model of ~\cite{SongMa2024PLB},
\begin{equation}
\Delta t_{\rm in} = \Delta t_{\rm in,c} + \alpha\,E_s ,
\end{equation}
where $\alpha$ is a free coefficient (s\,GeV$^{-1}$) and the common component $\Delta t_{\rm in,c}$ is Gaussian with mean $\mu$ and standard deviation $v$ (both in s). The model has four free parameters: $\aLV$ (equivalently $\ELV$), $\alpha$, $\mu$, and $v$. We use $\aLV$ in units of $10^{-18}$~GeV$^{-1}$ and $\ELV$ in units of $10^{17}$~GeV, so that $\aLV=10/\ELV$.

\subsection{Likelihood}
We adopt the same likelihood as the Bayesian analysis of ~\cite{SongMa2025Carpet3} (their Eq.~8, without priors). For $N$ photons it is
\begin{equation}
\mathcal{L}=\prod_{j=1}^{N}\frac{1}{\sqrt{2\pi V_j}}
\exp\!\left[-\frac{r_j^2}{2V_j}\right],
\label{eq:like}
\end{equation}
with residual $r_j=y_j-\aLV K_{1,j}-\alpha E_{s,j}-\mu$ and parameter-dependent variance
\begin{equation}
V_j=\aLV^2\sigma_{K_1,j}^2+\alpha^2\sigma_{E_s,j}^2+v^2+\sigma_{y,j}^2 ,
\end{equation}
Here, $\sigma_{K_1,j}$ and $\sigma_{E_s,j}$ represent the propagated uncertainties, while $\sigma_{y,j}$ represents the uncertainty in the measured quantity $y_j$. The parameter $v$ describes the intrinsic scatter in the common time-delay component. We work with
\begin{equation}
\chi^2\equiv-2\ln\mathcal{L}=\sum_j\left[\frac{r_j^2}{V_j}+\ln(2\pi V_j)\right].
\label{eq:chi2}
\end{equation}
The normalization term $\ln(2\pi V_j)$ must be kept because $V_j$ depends on the parameters. It also means that $\chi^2_{\min}$ is not a goodness-of-fit statistic and cannot be compared between datasets with different $N$.

\subsection{Profile likelihood}
The parameter of interest is $\ELV$, and $(\alpha,\mu,v)$ are nuisance parameters. For fixed $\ELV$ we minimize $\chi^2$ over the nuisance parameters, thereby defining the profile $\chi^2_p(\ELV)=\min_{\alpha,\mu,v}\chi^2$. The nuisance parameters are unbounded except for $v\ge0$ (a hard wall; $v$ enters only through $v^2$). We evaluate the profile on a grid of $500$ logarithmically spaced values of $\ELV$ between $10^{5}$ and $10^{19}$~GeV, and define $\Delta\chi^2(\ELV)=\chi^2_p(\ELV)-\chi^2_{p,\min}$. Assuming Wilks' theorem~\citep{Wilks1938}, $\Delta\chi^2$ follows a $\chi^2$ distribution with one degree of freedom, so $\Delta\chi^2=1$ and $4$ give the $68.3\%$ and $95.4\%$ confidence intervals,  respectively~\citep{RamakrishnanDesai2025,RamakrishnanDesai2025b}. The interval ends are found by linear interpolation between grid points, walking outwards from the minimum to the \emph{first} crossing on each side. The global best fit is obtained from five start points with $\aLV>0$ and $v\ge0$, keeping the lowest $\chi^2$.

\subsection{Minimization algorithms}
\label{sec:minimizers}
To check that the profiled minima and intervals do not depend on the minimizer, we used three different minimization algorithms for our profile likelihood analysis:
\begin{enumerate}
    \item the \textbf{Nelder--Mead} simplex method~\citep{NelderMead1965} (\texttt{scipy.optimize.fmin}~\citep{Virtanen2020}), derivative-free, applied to Eq.~(\ref{eq:chi2}) with a hard wall at $v<0$;
    \item the quasi-Newton \textbf{BFGS} method~\citep{Nocedal2006} (\texttt{scipy.optimize.minimize}) with the analytic gradient of Eq.~(\ref{eq:chi2});
    \item the \textbf{Levenberg--Marquardt} method~\citep{NR1992} (\texttt{scipy.optimize.least\_squares}, \texttt{method="lm"}) with the analytic Jacobian. Because Eq.~(\ref{eq:chi2}) is not a plain sum of squares, we write it as $\chi^2=\sum_j\rho_j^2$ with $\rho_j=\sqrt{T_j}$ and $T_j\equiv r_j^2/V_j+\ln(2\pi V_j)$. This is exact as long as every $T_j>0$, which we verify (the smallest $T_j$ over all datasets at the test point is $4.9$).
\end{enumerate}
The nuisance-parameter surface can have more than one local minimum. 
We therefore perform a multi-start minimization at each grid point,
using two initial guesses for Nelder--Mead and three for BFGS and
Levenberg--Marquardt, retaining the solution with the lowest
$\chi^2$. For BFGS and Levenberg--Marquardt, we additionally
perform warm-start sweeps outward from the grid point with the
minimum profile $\chi^2$, in both directions. At each successive
grid point, the best-fit nuisance parameters from the preceding
grid point are used as the initial guess, and the lower-$\chi^2$
solution between the warm-start and multi-start fits is retained.
This helps the optimizers track the same local-minimum branch
across the grid. The analytic gradients were checked against finite differences (agreement $\sim7\times10^{-5}$).

\section{Results}
\label{sec:results}

\subsection{Profile likelihood curves}
\begin{figure*}[t]
\centering
\includegraphics[width=0.85\textwidth]{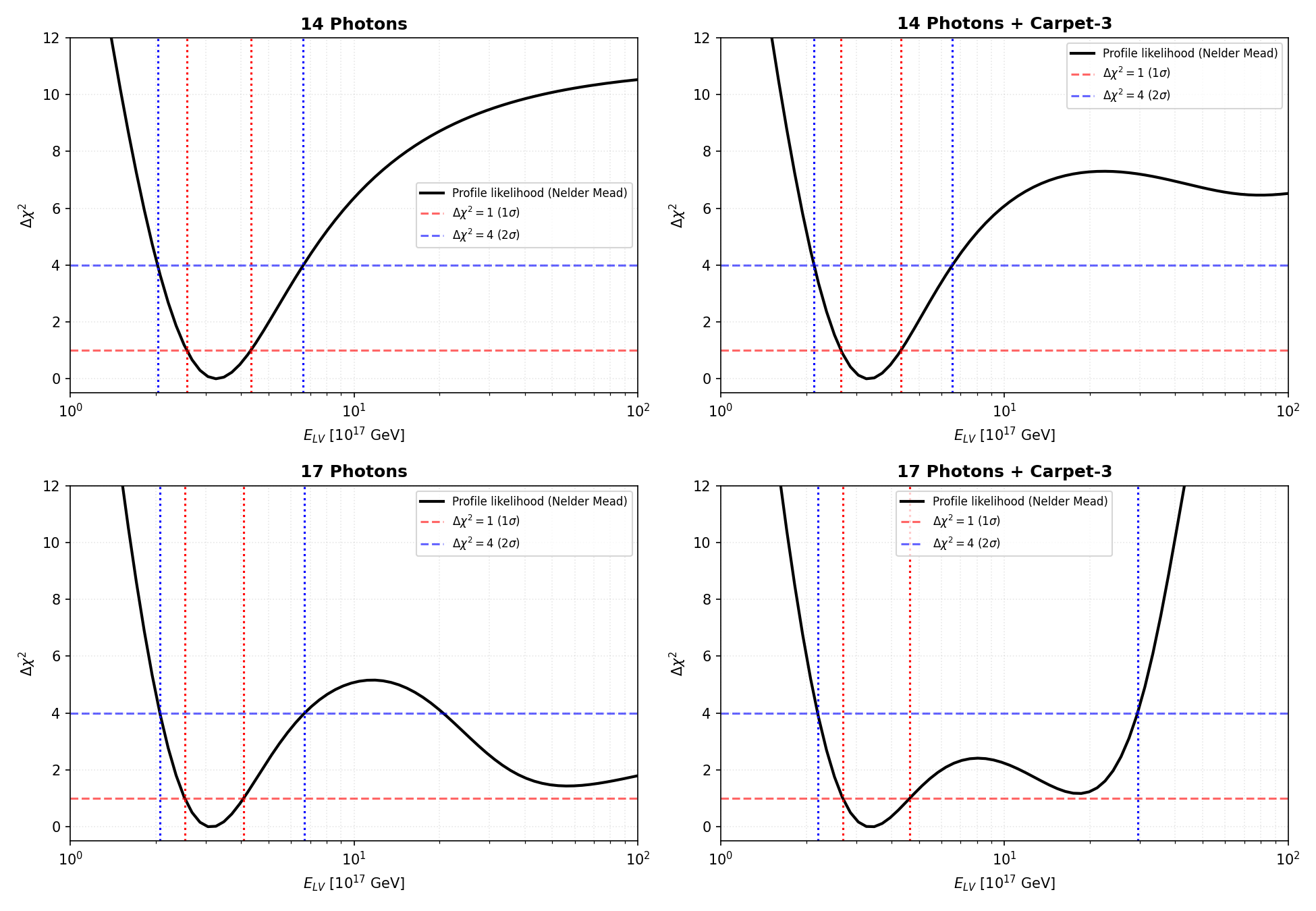}
\caption{Profile likelihood $\Delta\chi^2$ versus $\ELV$ (Nelder--Mead profile) for the four datasets. Horizontal dashed lines mark $\Delta\chi^2=1$ (red) and $4$ (blue); vertical dotted lines mark the first-crossing interval ends. The upper edge of the plotted range is $\ELV=10^{19}$~GeV.}
\label{fig:profiles}
\end{figure*}

Figure~\ref{fig:profiles} shows the profile likelihood for the four datasets, and Tables~\ref{tab:params} and~\ref{tab:intervals} list the best-fit parameters and the confidence intervals. In every case $\Delta\chi^2(\ELV)$ has a clear minimum at $\ELV\approx3\times10^{17}$~GeV, well below the Planck scale. The best-fit value ranges from $3.14\times10^{17}$~GeV (17 photons) to $3.38\times10^{17}$~GeV (17 photons + Carpet-3). The $1\sigma$ intervals are asymmetric, with the upper side wider, as expected since the LIV delay is $\propto1/\ELV$. The $2\sigma$ lower limits on $\ELV$ are $2.0$--$2.2\times10^{17}$~GeV.

The profile likelihood curves are not simple parabolas and the behavior at large values of  $\ELV$ differs between datasets (Fig.~\ref{fig:profiles}). For the 14-photon dataset $\Delta\chi^2$ rises monotonically to $\approx10.5$ at $\ELV=10^{19}$~GeV; adding the Carpet-3 photon lowers this value to $\approx6.5$. For the 17-photon dataset $\Delta\chi^2$ falls back below $4$ above $\ELV\approx2\times10^{18}$~GeV and is $\approx1.8$ at $10^{19}$~GeV, so the region allowed at $2\sigma$ is not connected and the no-LIV limit ($\aLV\to0$) is not excluded at $2\sigma$ by this dataset. The first-crossing interval for this dataset in Table~\ref{tab:intervals} does not capture this second region. With the Carpet-3 photon added, the $\Delta\chi^2$ curve of the 17-photon dataset rises steeply at large $\ELV$ and the $2\sigma$ region is bounded above at $2.9\times10^{18}$~GeV.

\begin{table*}[t]
\caption{Profile likelihood best-fit parameters. Units: $\ELV$ in $10^{17}$~GeV (errors are the $1\sigma$ first-crossing interval ends of the profile), $\alpha$ in s\,GeV$^{-1}$, $\mu$ and $v$ in s. $N$ is the number of photons. The best-fit values are the same for Nelder--Mead, BFGS and LM.}
\label{tab:params}
\begin{tabular}{lccccc}
Dataset & $N$ & $\ELV$ & $\alpha$ & $\mu$ & $v$ \\
\hline
14 photons             & 14 & $3.272^{+1.05}_{-0.69}$ & $-0.1286$ & $-4.233$ & $4.230$ \\
14 photons + Carpet-3  & 15 & $3.323^{+1.00}_{-0.67}$ & $-0.1423$ & $-2.997$ & $4.207$ \\
17 photons             & 17 & $3.136^{+0.94}_{-0.60}$ & $-0.1901$ & $-1.354$ & $4.157$ \\
17 photons + Carpet-3  & 18 & $3.373^{+1.26}_{-0.68}$ & $-0.1625$ & $-1.708$ & $4.268$ \\
\end{tabular}
\end{table*}

\begin{table}[t]
\caption{Profile likelihood confidence intervals for $\ELV$ (in $10^{17}$~GeV) from the grid scan. For the 17-photon dataset the $2\sigma$ region also contains a second, disconnected region extending from $\ELV\approx20$ to the end of the grid.}
\label{tab:intervals}
\begin{tabular}{lccc}
Dataset & $\ELV$ (best fit) & $1\sigma$ & $2\sigma$ \\
\hline
14 photons             & 3.272 & $[2.58,\,4.32]$ & $[2.03,\,6.63]$ \\
14 photons + Carpet-3  & 3.323 & $[2.66,\,4.32]$ & $[2.14,\,6.56]$ \\
17 photons             & 3.136 & $[2.53,\,4.08]$ & $[2.07,\,6.70]$ \\
17 photons + Carpet-3  & 3.373 & $[2.69,\,4.64]$ & $[2.19,\,29.72]$ \\
\end{tabular}
\end{table}

\subsection{Comparison with the Bayesian analysis}
Table~\ref{tab:comparison} compares our profile likelihood best fits with the Bayesian posterior medians of ~\cite{SongMa2025Carpet3}. The values of $\ELV$ agree to within $0.31\sigma$ of the Bayesian credible interval for every dataset, and $\alpha$ agree within $0.35\sigma$; the values of $\mu$ are consistent within $0.15\sigma$ and the scatter $v$ within $0.75\sigma$. 
The profile likelihood values of $v\approx4.2$~s are systematically below the posterior medians of $\approx5.0$--$5.3$~s. A difference of this sort is not unexpected between a maximum-likelihood estimate and the median of a posterior for a parameter bounded at zero.

\begin{table*}[t]
\caption{Comparison of this work (profile likelihood best fit and, for $\ELV$, $1\sigma$ interval) with the Bayesian results of ~\cite{SongMa2025Carpet3} (posterior median and $1\sigma$ credible interval). $\ELV$ is in units of $10^{17}$~GeV, $\alpha$ in s\,GeV$^{-1}$, and $\mu$ and $v$ in seconds.}
\label{tab:comparison}
\begin{tabular}{lcccccccc}
 & \multicolumn{2}{c}{$\ELV$} & \multicolumn{2}{c}{$\alpha$} & \multicolumn{2}{c}{$\mu$} & \multicolumn{2}{c}{$v$} \\
Dataset & PL & Bayesian & PL & Bayesian & PL & Bayesian & PL & Bayesian \\
\hline
14 photons
& $3.272^{+1.05}_{-0.69}$
& $3.04^{+1.23}_{-0.76}$
& $-0.1286$
& $-0.15^{+0.10}_{-0.11}$
& $-4.233$
& $-4.53^{+4.27}_{-4.43}$
& $4.230$
& $5.30^{+1.97}_{-1.47}$ \\

14 photons + Carpet-3
& $3.323^{+1.00}_{-0.67}$
& $3.02^{+0.98}_{-0.66}$
& $-0.1423$
& $-0.16^{+0.05}_{-0.07}$
& $-2.997$
& $-3.39^{+3.42}_{-3.61}$
& $4.207$
& $5.03^{+1.81}_{-1.39}$ \\

17 photons
& $3.136^{+0.94}_{-0.60}$
& $2.99^{+1.11}_{-0.65}$
& $-0.1901$
& $-0.20^{+0.07}_{-0.07}$
& $-1.354$
& $-1.04^{+3.55}_{-3.47}$
& $4.157$
& $5.10^{+2.04}_{-1.51}$ \\

17 photons + Carpet-3
& $3.373^{+1.26}_{-0.68}$
& $3.30^{+1.80}_{-0.77}$
& $-0.1625$
& $-0.17^{+0.07}_{-0.06}$
& $-1.708$
& $-1.43^{+3.54}_{-3.28}$
& $4.268$
& $5.26^{+2.14}_{-1.53}$ \\
\end{tabular}
\end{table*}

\subsection{Optimizer comparison}

\begin{figure}[t]
\centering
\includegraphics[width=\linewidth]{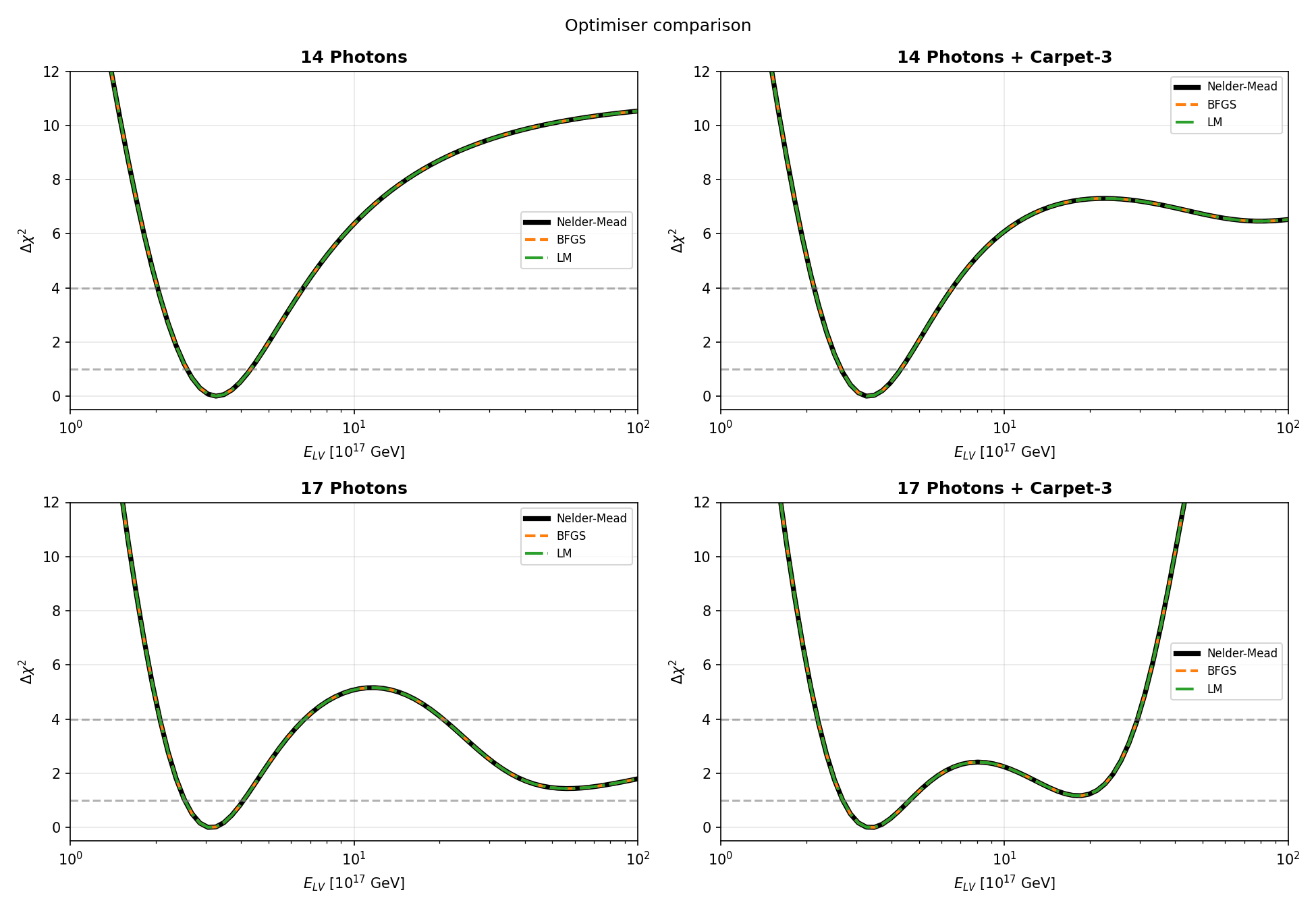}
\caption{Overlay of the profile likelihood curves ($\Delta\chi^2$ versus $\ELV$) computed with Nelder--Mead, BFGS and Levenberg--Marquardt for the four datasets.}
\label{fig:opt_comparison}
\end{figure}

Figure~\ref{fig:opt_comparison} overlays the profile curves obtained with Nelder--Mead, BFGS and Levenberg--Marquardt. Table~\ref{tab:diag} lists the largest difference between the profile curves of BFGS and LM and that of Nelder--Mead over the comparison grid. For all four datasets, the maximum differences are of order $10^{-9}$ in $\Delta\chi^2$, showing excellent agreement between the three minimizers. Although a small number of individual minimization attempts were flagged as non-converged or showed sensitivity to the initial parameter values, these did not produce any appreciable differences in the resulting profile curves. The best-fit parameters and the $1\sigma$ and $2\sigma$ intervals are identical for all three minimizers (Tables~\ref{tab:params} and~\ref{tab:intervals}).

The multi-start procedure matters: for the datasets that contain the Carpet-3 photon or the 17 photons, the different start points disagree on $\chi^2$ by more than $0.01$ at some grid points, indicating that the nuisance surface has multiple local minima there. Taking the lowest $\chi^2$ protects against this.

\begin{table}[t]
\caption{Agreement between minimizers. $\max|\delta\Delta\chi^2|$ is the largest difference between a minimizer's profile curve and the Nelder--Mead curve over the comparison grid.} 
\label{tab:diag}
\begin{tabular}{lcc}
Dataset & BFGS & LM \\
\hline
14 photons             & $4.02\times10^{-10}$ & $3.76\times10^{-10}$ \\
14 photons + Carpet-3  & $1.59\times10^{-9}$  & $1.59\times10^{-9}$  \\
17 photons             & $1.09\times10^{-9}$  & $9.81\times10^{-10}$ \\
17 photons + Carpet-3  & $1.37\times10^{-9}$  & $1.16\times10^{-9}$  \\
\end{tabular}
\end{table}

\section{Discussion}
\label{sec:discussion}

The profile likelihood and Bayesian analyses of the same data and likelihood give consistent values of $\ELV$ and of the nuisance parameters, so the best fit $\ELV\sim3\times10^{17}$~GeV found in ~\cite{SongMa2025Carpet3} does not depend on the statistical framework. This parallels the agreement between the profile likelihood and Bayesian results for GRB~190114C~\citep{RamakrishnanDesai2025b}. Adding the Carpet-3 photon changes the best-fit $\ELV$ by at most $0.25\times10^{17}$~GeV, which is well within the corresponding  $1\sigma$ uncertainties. However, it significantly  changes the large-$\ELV$ behavior of the profile (Fig.~\ref{fig:profiles}), so the statement that the Carpet-3 photon is consistent with the LIV fit refers to the neighborhood of the minimum.

The best-fit $\ELV\sim3\times10^{17}$~GeV is $\sim0.03\,E_{\rm Pl}$. It is far below the lower limits from other observations: LHAASO observations of the TeV afterglow of GRB~221009A give $E_{\rm QG,1}\gtrsim10\,E_{\rm Pl}$ for linear LIV~\citep{Cao2024LIV}; MAGIC observations of GRB~190114C give $E_{\rm QG,1}\gtrsim0.6\times10^{19}$~GeV~\citep{Acciari2020}; and \textit{Fermi}-LAT observations of GRB~090510 and other bursts give limits at or above the Planck scale~\citep{Abdo2009,Vasileiou2013}. Our best-fit value for $\ELV$ is therefore substantially below the lower limits obtained from other GRB observations, although these constraints involve different bursts and, in some cases, different assumptions about the intrinsic emission. However to be conservative we  do not interpret our results as evidence for LIV, given the conflict with the aforementioned limits.

\section{Conclusions}
\label{sec:conclusions}

We have carried out a profile likelihood analysis of the energy-dependent sub-luminal linear  LIV time-delay model of Song and Ma~\cite{SongMa2025Carpet3} using four photon datasets that include GeV--TeV photons from several GRBs and the Carpet-3 300~TeV event from GRB~221009A. Our main findings are:
\begin{enumerate}
    \item The profile likelihood gives $\ELV\simeq(3.1$--$3.4)\times10^{17}$~GeV for all four datasets, with $1\sigma$ intervals of about $-0.7/+1.0\times10^{17}$~GeV and $2\sigma$ lower limits of $2.0$--$2.2\times10^{17}$~GeV. These agree with the Bayesian results of ~\cite{SongMa2025Carpet3} to within $0.3\sigma$ for $\ELV$.
    However, we note that our result should not be construed as evidence for LIV,
    since multiple other spectral lag analyses of GRBs have found a lower limit, which is two orders of magnitude greater than the best-fit value of $E_{LV}$~\citep{Abdo2009,Vasileiou2013,Cao2024LIV}. 
    \item The profile curves are not parabolic. For the 17-photon dataset the $2\sigma$ region is not connected and the no-LIV limit is not excluded at $2\sigma$, while adding the Carpet-3 photon barely changes the best-fit $\ELV$ but changes the large-$\ELV$ behavior of the profile.
    \item 
    The three minimization algorithms yield consistent best-fit parameters and confidence intervals, except for one non-converged Nelder–Mead fit at large $\ELV$.
\end{enumerate}

\bibliographystyle{oup-abbrvnat}
\bibliography{references}

\end{document}